\documentclass[11pt]{article}

\usepackage{amssymb} 
\usepackage{amsmath}     
\usepackage{amsthm}
\usepackage{todonotes}
\usepackage{mathtools}
\usepackage{a4wide}
\usepackage{graphicx}
\usepackage{hyperref}

\usepackage[ruled,vlined,linesnumbered]{algorithm2e}
\SetKw{KwNot}{not}
\SetKw{KwOR}{or}
\SetKw{KwAND}{and}
\SetKw{KwExitFor}{exit for-loop}
\SetKw{KwStep}{Step}

\usepackage{authblk}

\newtheorem{thm}{Theorem}
\newtheorem{lem}{Lemma}

\newtheorem{cor}{Corollary}
\newtheorem{prop}{Proposition}

\newtheorem{cla}{Claim}

\begin{document}

\title{Inapproximability of minmax regret optimization problems with interval costs}

\author[1]{Adam Kasperski\footnote{Corresponding author}}
\author[1]{Pawe{\l} Zieli\'nski}

\affil[1]{
Wroc{\l}aw  University of Science and Technology, Wroc{\l}aw, Poland\\
            \texttt{\{adam.kasperski,pawel.zielinski\}@pwr.edu.pl}}

\date{}

\maketitle

 \begin{abstract}
Many polynomially solvable optimization problems become strongly NP-hard under the minmax regret criterion with interval costs. Nevertheless, they admit a simple 2-approximation algorithm based on the midpoint scenario. In this paper, we establish approximation lower bounds for three fundamental minmax regret optimization problems. Assuming the Unique Games Conjecture, we show that the minmax regret linear programming and assignment problems are hard to approximate within factors smaller than $(12+2\sqrt{2})/(13+\sqrt{2})$ and $4/3$, respectively. We also prove that computing an optimal minmax regret solution to a linear program is strongly NP-hard, even when all cost intervals are either $[0,0]$ or $[0,1]$. Finally, we show that minmax regret spanning tree problem is hard to approximate within a factor of $1.00256937$, even when all edge costs belong to the same interval $[0,1]$. This improves the best previously known inapproximability bound for the equivalent central spanning tree problem.
   \end{abstract}
  
\noindent \textbf{Keywords}: robust optimization, interval data, min-max regret, approximation algorithms

\section{Minmax regret optimization problem with interval costs}

Consider a generic optimization problem with a linear objective function
\begin{equation}
\label{optp}
\min_{\pmb{x}\in\mathbb{X}} \pmb{c}^T\pmb{x},
\end{equation}
where $\pmb{c}\in \mathbb{R}_{+}^n$ is a vector of nonnegative objective function coefficients and $\mathbb{X}\subseteq \mathbb{R}_{+}^n$ is a set of  feasible solutions which is assumed to be compact (closed and bounded). For each variable $x_i$, $i\in [n]$, we define an interval cost $[\underline{c}_i,\overline{c}_i]\subseteq R_{+}$. Scenario set $\mathcal{U}$ is the Cartesian product of the cost intervals. The maximum regret of solution $\pmb{x}$ is defined as
\begin{equation}
\label{regr}
R(\pmb{x})=\max_{\pmb{c}\in \mathcal{U}}(\pmb{c}^T\pmb{x}-\min_{\pmb{y}\in \mathbb{X}} \pmb{c}^T\pmb{y})
\end{equation}
A scenario that maximizes the right-hand side of~(\ref{regr}) is called the worst-case scenario for $\pmb{x}$ and the corresponding solution $\pmb{y}$ is called the worst-case alternative for $\pmb{x}$. It is not difficult to show (see, e.g.~\cite{CO10}) that for any solution $\pmb{x}\in \mathbb{X}$ there is always an extreme worst-case scenario in which $c_i=\underline{c}_i$ or $c_i=\underline{c}_i$ for each $i\in [n]$.
We wish to solve the following minmax regret optimization problem:
\begin{equation}
\label{minmaxr}
	\min_{\pmb{x}\in \mathbb{X}} R(\pmb{x}).
\end{equation}


Problem~(\ref{minmaxr}) is NP-hard for most basic optimization problems (see~\cite{KY97} and~\cite{ABV09, KZ16b} for surveys). However, if~(\ref{optp}) can be solved in polynomial time, then~(\ref{minmaxr}) is approximable within~2 by using a simple mid-point approximation algorithm proposed in~\cite{KZ06} and extended in~\cite{CO10}. This algorithm simply outputs an optimal solution to problem~(\ref{optp}) for the scenario in which $c_i=0.5(\underline{c}_i+\overline{c}_i)$, $i\in[n]$. Observe that~(\ref{minmaxr}) is not at all approximable if the deterministic problem~(\ref{optp}) is NP-hard. In this case computing a solution $\pmb{x}\in \mathbb{X}$ such that $R(\pmb{x})=0$ is NP-hard.

\subsection{Combinatorial problems}
\label{sec:comb}
Consider a special variant of the problem in which $\mathbb{X}\subseteq \{0,1\}^n$. In this case~(\ref{optp}) is called a combinatorial optimization problem. Vector $\pmb{x}\in \mathbb{X}$ is then a characteristic vector of some object $X$ composed of elements of some finite set $E=\{e_1,\dots,e_n\}$. For combinatorial problems, we will use the notation $f(X,\pmb{c})=\pmb{c}^T\pmb{x}=\sum_{e_i\in X} c_i$, where $\pmb{x}$ is a characteristic vector of $X\subseteq E$. We will also use $f^*(\pmb{c})=\min_{\pmb{x}\in \mathbb{X}}\pmb{c}^T\pmb{x}$. The maximum regret of $X$ can then be expressed as follows:
$$R(X)=\max_{\pmb{c}\in \mathcal{U}} (f(X,\pmb{c})-f^*(\pmb{c}))$$
For combinatorial problems, an extreme worst-case scenario  $\pmb{c}\in \mathcal{U}$ for a given solution $\pmb{x}\in \mathbb{X}$ (accordingly for $X\subseteq E$) can be immediately computed, that is $c_i=\overline{c}_i$ if $x_i=1$ ($e_i\in X$) and $c_i=\underline{c}_i$, otherwise.

\section{Minmax regret linear programming}

Assume that $\mathbb{X}=\{\pmb{x}: \pmb{B}\pmb{x}\leq \pmb{b}, \pmb{x}\geq \pmb{0}\}$ is a polytope in $\mathbb{R}^n$ defined by a system of linear constraints. Averbakh and Lebedev~\cite{AV05} established the strong NP-hardness of evaluating the maximum regret of a given feasible solution $\pmb{x}\in \mathbb{X}$. Their reduction uses cost intervals containing negative values. However, it does not directly establish the NP-hardness of finding an optimal solution without evaluating its maximum regret. Conde~\cite{CO10} showed that a 2-approximate solution for the problem can be obtained in polynomial time, even if its maximum regret cannot be evaluated in polynomial time.  In this section, we will show that computing an optimal minmax regret solution is strongly NP-hard and also hard to approximate within a specified constant factor.

In the following we will use the following characterization of the problem, which is easy to prove:

\begin{lem}
\label{leml1}
Assume that variables $x_i$, $i\in I$, have interval costs $[0,1]$ and the remaining variables in $[n]\setminus I$ have interval costs $[0,0]$. Then
$$R(\pmb{x})=\max_{\pmb{y}\in \mathbb{X}} \sum_{i\in I}[x_i-y_i]_{+},$$
where $[a]_{+}=\max\{0,a\}$.
\end{lem}

Consider the following maximum cut problem. Given an undirected graph $G=(V,E)$, where $|E|=m>0$, a cut is a 
partition of the vertex set $V$ into two disjoint 
subsets $V_1$ and $V_2$. The size of the cut is 
the number of edges having one endpoint in $V_1$ 
and the other in $V_2$. We will use $\alpha(G)$ to denote the size of the maximum cut of $G$.

\begin{thm}[\cite{KGMD07}, Theorem~1]
\label{thmcut}
Assume that the Unique Games Conjecture is true. Then for every constant $-1<\gamma<0$ and $\epsilon > 0$, it is
NP-hard to distinguish instances of the maximum cut problem such that $\alpha(G)\geq \frac{1}{2}(1-\gamma)m$ from instances such that $\alpha(G)\leq ((\arccos \gamma)/\pi + \epsilon)m$
\end{thm}

Let $G=(V,E)$ be an instance of the maximum cut problem, where $|E|=m$. We will build an instance of the minmax regret LP problem as follows. We introduce variables $t_i$ for $i\in V$, $x_{ij}^+, x_{ij}^-$ for $\{i,j\}\in E$ and $h$, $z^+$, $z^-$. The polytope $\mathbb{X}$ is described by the following linear constraints:

\begin{equation}
\label{defB}
\begin{array}{llll}
	0\leq h \leq 1\\
	0\leq t_i\leq 1-h & i\in V\\
	x^+_{ij}=\frac{1}{2}(1+t_i-t_j) &\{i,j\}\in E\\
	x^-_{ij}=\frac{1}{2}(1-t_i+t_j) & \{i,j\}\in E\\
	z^+=\frac{1}{2}mh\\
	z^-=\frac{1}{2}m(1-h)
\end{array}
\end{equation}
The variables $t_i$, $i\in V$ and $h$ have cost intervals $[0,0]$ and all the remaining variables have costs $[0,1]$. We can easily transform the equations into inequalities to obtain the required description of $\mathbb{X}$. Observe that all variables are nonnegative. The formulation has $O(|V| + m)$ variables and constraints. Furthermore, after clearing denominators, all coefficients have magnitude $O(m)$. Therefore, the instance can be created in polynomial time.

Each point of the polytope~(\ref{defB}) is uniquely determined by $h$ and $t_i$, $i\in V$. Therefore, each feasible solution is uniquely determined by a feasible pair $(h,\pmb{t})$. Similarly, the worst-case alternative for any solution $(h,\pmb{t})$ is uniquely determined by $s$ and $u_i$, $i\in V$. Hence, by Lemma~\ref{leml1} and the definition of the cost intervals we obtain the following characterization of the maximum regret of $(h,\pmb{t})$:

\begin{equation}
\label{wclin}
\begin{array}{lllll}
R(h,\pmb{t}) & =\displaystyle \max_{\substack{s\in [0,1] \\ u_i\in [0,1-s], i\in V}} \frac{1}{2}\sum_{\{i,j\}\in E} \left(\left[t_i-t_j-u_i+u_j\right]_{+}+\left[t_j-t_i-u_j+u_i\right]_{+}\right)\\
& \displaystyle+\frac{1}{2}\left(\left[m(h-s)\right]_+ +\left[m(s-h)\right]_{+}\right)=\\
&\displaystyle =\max_{\substack{s\in [0,1] \\ u_i\in [0,1-s], i\in V}} \frac{1}{2}\sum_{\{i,j\}\in E} |t_i-t_j-u_i+u_j|+\frac{1}{2}m|h-s|
\end{array}
\end{equation}

\begin{lem}
\label{lemlp1}
For each $h\in [0,1]$ and $\pmb{t}\in [0,1-h]^{|V|}$
$$R(h,\pmb{0})\leq R(h,\pmb{t})$$
\end{lem}
\begin{proof}
Fix $h\in [0,1]$. Solution $t_i=0$, $i\in V$ is feasible for $h$. Let $s\in [0,1]$ and $u_i\in [0,1-s]$, $i\in V$, be a worst-case alternative for $(h,\pmb{0})$.
Choose any feasible $(h,\pmb{t})$. We get, by~(\ref{wclin})
\begin{equation}
\label{ie1}
R(h,\pmb{t})\geq \frac{1}{2}\sum_{\{i,j\}\in E}|t_i-t_j-u_i+u_j|+\frac{1}{2}m|h-s|.
\end{equation}
Now choose $\overline{u}_i=1-s-u_i$, $i\in V$.  Because $0\leq \overline{u}_i\leq 1-s$, we get
\begin{equation}
\label{ie2}
R(h,\pmb{t})\geq\frac{1}{2}\sum_{\{i,j\}\in E}|t_i-t_j-\overline{u}_i+\overline{u}_j|+\frac{1}{2}m|h-s|= \frac{1}{2}\sum_{\{i,j\}\in E}|t_i-t_j+u_i-u_j|+\frac{1}{2}m|h-s|
\end{equation}
Adding~(\ref{ie1}), (\ref{ie2}) and dividing the result by~2 yields
$$R(h,\pmb{t})\geq \frac{1}{4}\sum_{\{i,j\}\in E}\left(|t_i-t_j-u_i+u_j|+|t_i-t_j+u_i-u_j|\right)+\frac{1}{2} m|h-s|$$
Using the triangle inequality $|a-b|+|a+b|=|a+b|+|b-a|\geq |(a+b)+(b-a)|=2|b|$, we obtain by~(\ref{wclin})
$$R(h,\pmb{t})\geq \frac{1}{2}\sum_{\{i,j\}\in E}|u_i-u_j|+\frac{1}{2} m|h-s|=R(h,\pmb{0}),$$
which completes the proof.
\end{proof}

\begin{lem}
\label{lemlp2}
	For each $h\in [0,1]$, the following equality is true:
	$$R(h,\pmb{0})=\frac{1}{2}\max\left\{\alpha(G)+mh, m(1-h)\right\}$$
\end{lem}
\begin{proof}
Using~(\ref{wclin}) we get
$$R(h,\pmb{0})=\max_{\substack{s\in [0,1] \\ u_i\in [0,1-s], i\in V}} \frac{1}{2}\sum_{\{i,j\}\in E}|u_i-u_j|+\frac{1}{2}m|h-s|.$$
Changing the variables $u_i=(1-s)b_i$, $b_i\in [0,1]$, $i\in V$, we get the following equivalent reformulation
$$
\begin{array}{llll}
R(h,\pmb{0})= &   \max & \displaystyle \frac{1}{2}(1-s)\sum_{\{i,j\}\in E} |b_i-b_j|+\frac{1}{2}m|h-s|\\
& &  s\in [0,1] \\
& &  b_i\in [0,1]&  i\in V
\end{array} $$
For any fixed $s\in[0,1]$, the function $\sum_{\{i,j\}\in E}|b_i-b_j|$ is convex in $\pmb{b}$. Hence its maximum over the hypercube $[0,1]^{|V|}$ is attained at a vertex of the hypercube. Consequently,
$$
\max_{\boldsymbol b\in\{0,1\}^{|V|}}
\sum_{\{i,j\}\in E}|b_i-b_j|
=\alpha(G).
$$
It follows that
$$
R(h,\mathbf 0)=
\max_{s\in[0,1]}
\left\{
\frac{1-s}{2}\alpha(G)+\frac{m}{2}|h-s|
\right\}.
$$
Since the objective function is now convex in $s$, its maximum over the interval $[0,1]$ is attained at $s=0$ or $s=1$. Evaluating the objective function at these two points yields
$R(h,\pmb 0)=
\frac12\max\{\alpha(G)+mh,m(1-h)\},
$
which completes the proof.
\end{proof}
\begin{lem}
\label{lemlp3}
The following equality holds:
$$R^*=\frac{\alpha(G)+m}{4}$$
and $R(h,\pmb{0})$ is minimized for
$$h^*=\frac{m-\alpha(G)}{2m}$$
\end{lem}
\begin{proof}
By Lemma~\ref{lemlp1} and Lemma~\ref{lemlp2}, we get
 $$R^*=\min_{h\in [0,1]} R(h,\pmb{0})=\min_{h\in [0,1]} \frac{1}{2}\max\left\{\alpha(G)+mh, m(1-h)\right\}$$
For $h=0$, $\alpha(G)+mh\leq m(1-h)$. For $h=1$, $\alpha(G)+m>m(1-h)$. The function $\alpha(G)+mh$ is strictly increasing, whereas $m(1-h)$ is  strictly decreasing in $h\in [0,1]$. So, the minimum is attained when $\alpha(G)+mh^*=m(1-h^*)$, which yields $h^*=\frac{m-\alpha(G)}{2m}$ and $R^*=\frac{1}{2}(\alpha(G)+\frac{1}{2}(m-\alpha(G)))=\frac{\alpha(G)+m}{4}$.
\end{proof}

\begin{thm}
Computing an optimal minmax regret LP solution is strongly NP-hard even for cost intervals $[0,0]$ and $[0,1]$. Furthermore, assuming the UGC, there is  no $\rho$-approximation algorithm for the minmax regret LP problem with $1\leq \rho<\frac{12+2\sqrt{2}}{13+\sqrt{2}}\simeq 1.02873$ unless P=NP.
\end{thm}
\begin{proof}
Consider an instance $G$ of the maximum cut problem. We build the corresponding instance of the minmax regret LP problem. By Lemma~\ref{lemlp3}, for any optimal solution $(h^*,t^*)$, we can recover $\alpha(G) = m(1-2h^*)$ without evaluating its regret. Since the maximum cut problem is NP-hard, the first assertion follows

Let us  execute the $\rho$-approximation algorithm for the instance of the minmax regret LP problem created. By Lemmas~\ref{lemlp1}-\ref{lemlp3}, the algorithm returns in polynomial time a solution $(\hat{h},\hat{\pmb{t}})$ such that
$$\frac{1}{2}\max\{\alpha(G)+m\hat{h}, m(1-\hat{h})\}\leq R(\hat{h},\hat{\pmb{t}})\leq \rho \frac{\alpha(G)+m}{4}.$$
Fix two constants $0\leq b< a\leq 1$. Consider two cases:
\begin{enumerate}
	\item $\alpha(G)\geq a m$. Then $\frac{1}{2}(\alpha(G)+m\hat{h})\leq \rho \frac{\alpha(G)+m}{4}$ and $m\hat{h}\leq \rho\frac{\alpha(G)+m}{2}-\alpha(G)$, $m\hat{h}\leq \alpha(G)(\rho/2-1)+\rho m/2$, $\hat{h}\leq \frac{1}{2}\rho+\frac{\alpha(G)}{m}(\rho/2-1)\leq \frac{1}{2}\rho+a(\rho/2-1):=L$, where the last inequality follows from $0\leq \rho\leq 2$.
	
	\item $\alpha(G)\leq b m$. Then $\frac{1}{2}m(1-\hat{h})\leq \rho  \frac{\alpha(G)+m}{4}$, $m\hat{h}\geq m-\rho  \frac{\alpha(G)+m}{2}$ and $\hat{h}\geq 1-\rho \frac{b+1}{2}:=H$
\end{enumerate}
Now, choose $\gamma=-\sqrt{2}/2$ in Theorem~1.
Then $a=\frac{1-\gamma}{2}
=\frac{1}{2}+\frac{\sqrt{2}}{4}$
and
$b=\frac{\arccos\gamma}{\pi}+\epsilon
=\frac{3}{4}+\epsilon$.
Since
\[
\frac{2(1+a)}{2+a+b}
=\frac{12+2\sqrt{2}}{13+\sqrt{2}+4\epsilon},
\]
for any fixed
\[
1\leq\rho<\frac{12+2\sqrt{2}}{13+\sqrt{2}},
\]
we can choose a sufficiently small constant $\epsilon>0$
such that
\[
\rho<\frac{2(1+a)}{2+a+b}.
\]
Consequently, $L<H$. By comparing the value of $\hat{h}$
with a fixed rational constant $\theta\in(L,H)$,
we can distinguish the instances from Theorem~1
in polynomial time, a contradiction unless
$\mathrm{P}=\mathrm{NP}$.
\end{proof}
\section{Minmax regret assignment}

Consider a  graph $G=(V,E)$. A matching $M\subseteq E$ is a subset of the edges such that no two edges in $M$ share the same endpoint. We will use $\nu(G)$ to denote the cardinality of a maximum matching in $G$.  A vertex cover $C\subseteq V$ is a subset of nodes such that every edge in $E$ is incident to at least one node in $C$. The minimum cardinality of a vertex cover of $G$ is denoted as $\tau(G)$. A bipartite graph $G$ is a graph whose vertices can be divided into two disjoint sets $V_1$ and $V_2$ so that every edge has one endpoint in $V_1$ and the other in $V_2$. By K{\"o}nig's theorem, in every bipartite graph $\nu(G)=\tau(G)$. 

In the \emph{minimum vertex cover} problem we are given a graph $G=(V,E)$ and we seek a vertex cover of the minimum cardinality $\tau(G)$. The following result is known:
\begin{thm}[\cite{KR08}]
\label{thm6}
If the Unique Games Conjecture is true, then the vertex cover problem is hard to approximate within $2-\epsilon$ for any $\epsilon>0$.
\end{thm}

Let us now define the \emph{minmax regret assignment} problem.
We are given a  complete bipartite graph $G=(V_1\cup V_2,E)$, with $E=V_1\times V_2$, $V_1\cap V_2=\emptyset$, $|V_1|=|V_2|$. So, an edge $\{u,v\}$ exists between any pair of nodes $u\in V_1$, $v\in V_2$.  An \emph{assignment} $M\subseteq E$ is a \emph{perfect matching} in $G$, i.e. matching such that $|M|=|V_1|=|V_2|$. Let $\mathcal{A}$ be the set of all assignments in $G$. Using the notations from Section~\ref{sec:comb}, we consider the following problem:
$$R^*=\min_{M\in \mathcal{A}}R(M)=\min_{M\in \mathcal{A}}\max_{\pmb{c}\in \mathcal{U}} (f(M,\pmb{c})-f^*(\pmb{c})).$$
The minmax regret assignment problem is strongly NP-hard~\cite{ABV05}.

\begin{figure}[htbp]
\begin{center}
\includegraphics[height=6cm]{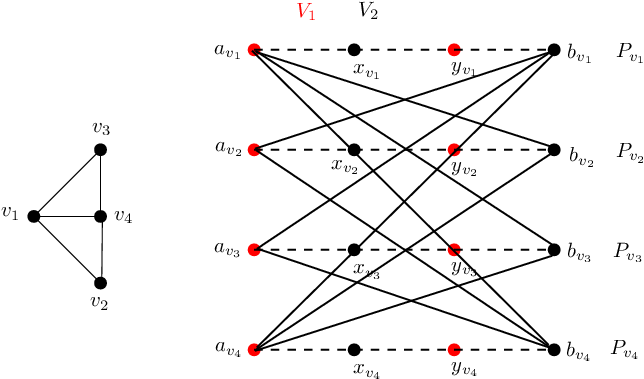}
\caption{A sample reduction. Graph $G$ and the corresponding bipartite graph $H[G]$.}
\label{figred1}
\end{center}
\end{figure}

Let $G=(V,E)$ be a given undirected graph.
We build an undirected graph $H[G]=(V[G],E[G])$ as follows. For each $v\in V$ we create nodes $P_v=\{a_v, x_v, y_v, b_v\}$ and edges $\{a_v,x_v\}$, $\{x_v, y_v\}$, $\{y_v,b_v\}$ which form the path $a_v-x_v-y_v-b_v$. Then for each $\{u, v\}\in E$ we add edges $\{a_u,b_v\}$ and $\{a_v, b_u\}$. A sample construction is shown in Figure~\ref{figred1}.

Graph $H[G]$ is bipartite as $V_1[G]$ contains all nodes $a_v, y_v$, $v\in V$ and $V_2[G]$ contains all nodes $x_v, b_v$, $v\in V$. 
A set of nodes $D\subseteq V[G]$ is called \emph{admissible} if after removing $D$ from $H[G]$, together with all incident edges, the remaining nodes have degree at most~1 (equivalently, the remaining edges form a matching). Let $\phi(H[G])$ be the minimum cardinality of such a set $D$.

\begin{lem}
\label{lem1}
For each admissible set $D$ in $H[G]$, we can construct in polynomial time a vertex cover $C$ in $G$ such that $|C|\leq |D|-|V|$.
Furthermore, the following equality is true
$$\phi(H[G])=|V|+\tau(G)$$
\end{lem}
\begin{proof}
Let  $D\subseteq V[G]$ be an admissible set. Let  $d_v=|D\cap P_v|$, $v\in V$, and  $S=\{v\in V: d_v=1\}$. We will show that for any two nodes $u,v\in S$, $\{u,v\}\notin E$. Suppose, by contradiction that $\{u,v\}\in E$, so we have a situation depicted in Figure~\ref{fig3} where $u=v_1$ and $v=v_2$. 

\begin{figure}[htbp]
\begin{center}
\includegraphics[height=3cm]{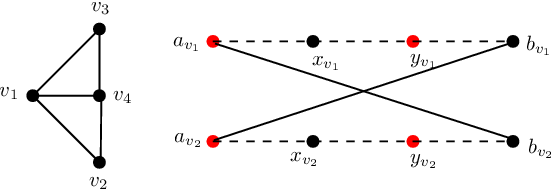}
\caption{Illustration of the proof}\label{fig3}
\label{figred}
\end{center}
\end{figure}

It is easy to see that if we remove one node in $\{a_{v_1},x_{v_1},y_{v_1},b_{v_1}\}$ and one node from $\{a_{v_2},x_{v_2},y_{v_2},b_{v_2}\}$, then there must remain a node with two incident nodes, a contradiction the assumption that $D$ is admissible. Hence $S$ is an independent set in $G$, $C=V\setminus S$ is a vertex cover in $G$, and $P_v$ for $v\in C$ has at least 2 nodes in $D$. We get
$$ |D|=\sum_{v\in V} d_v\geq |S|+2|C|=|V|+|C|,$$
as $|V|=|S|+|C|$,
which proves the first part of the lemma.

Let $D^*$ be an admissible set of the minimum cardinality. Similar reasoning as previously (with vertex cover $C^*$ corresponding to $D^*$) leads to
$$\phi(H[G])=|D^*|\geq |V|+|C^*|\geq |V|+\tau(G).$$

Let $C$ be a minimum vertex cover in $G$. Let us create set $$D_C=\{x_v: v\notin C\}\cup\{a_v: v\in C\}\cup \{b_v: v\in C\}.$$ Set $D_C$ is admissible (see Figure~\ref{fig4}). Indeed, because $C$ is vertex cover all the solid edges are removed. Also, after removing edges incident to $x_v$ if $v\notin C$, the remaining edges form a matching.

\begin{figure}[htbp]
\begin{center}
\includegraphics[height=6cm]{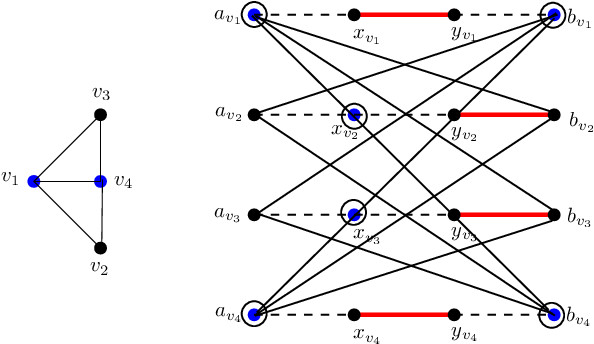}
\caption{Illustration of the proof.}\label{fig4}
\label{figred}
\end{center}
\end{figure}

We get 
$$\phi(H[G])\leq |D_C|=(|V|-|C|)+2|C|=|V|+|C|= |V|+\tau(G),$$
which proves the second part of the lemma.
\end{proof}

Let us now extend graph $H[G]$ to a complete bipartite graph $\overline{H}[G]$ by adding the missing edges leading from $V_1[G]$ to $V_2[G]$. All original edges of $H[G]$ have interval costs $[0,1]$ and all new ones have interval costs $[1,1]$. The graph $\overline{H}[G]$ is an instance of the \textsc{RAss} problem. 

\begin{lem}
\label{lem2}
Let $M$ be an assignment in $\overline{H}[G]$ and $H[G]-M$ be the graph resulting from removing all edges in $M\cap E[H]$ from $H[G]$. Then
\begin{enumerate}
\item $R(M)=\nu(H[G]-M)$
\item 
$R^*=\phi(H[G])$
\end{enumerate}
\end{lem}
\begin{proof}
Let $n=|V_1[G]|=|V_2[G]|$ be the cardinality of assignments (perfect matchings) in $\overline{H}[G]$.
Let $\pmb{c}(M)$ be a worst-case scenario for the assignment $M$ and let $M'$ be an optimal assignment under $\pmb{c}(M)$. In the worst-case scenario  the costs of all edges of $M$ are set to~1 and the costs of the remaining edges are $0$ if $e\in E[G]\setminus M$ and $1$, otherwise. For every assignment $Q$, the zero-cost edges selected by $Q$ form a matching in $H[G]-M$. Hence the cost of $M'$ under $\pmb{c}(M)$ is at least $n-\nu(H[G]-M)$. Take a maximum matching of $H[G]-M$. Since the graph $\overline{H}[G]$ is complete bipartite, this matching extends to a perfect matching. The resulting assignment contains exactly $\nu(H[G]-M)$  zero-cost edges and therefore has cost $n-\nu(H[G]-M)$. It follows that $R(M)=n-(n-\nu(H[G]-M))=\nu(H[G]-M)$. 

Let $M^*$ be an optimal assignment. By K{\"o}nig's theorem, the bipartite graph $H[G]-M^*$ has a vertex cover $C$ of size $\nu(H[G]-M^*)$. The set $C$ is admissible in $H[G]$, so $\phi(H[G])\leq |C|=\nu(H[G]-M^*)=R(M^*)$.

Let $D^*$ be a minimum admissible set in $H[G]$. Then all edges in $H[G]-D^*$ form a matching $F$ in $H[G]$. Let us complete  matching $F$ to the assignment $M$ by adding a number of edges in $\overline{H}[G]$. Set $D^*$ must cover all edges in $H[G]-F$ and thus $H[G]-M$. Therefore any matching in $H[G]-M$  has the size at most $|D^*|$. It follows that $R^*\leq R(M)=v(H[G]-M)\leq |D^*|=\phi(H[G])$.
\end{proof}

\begin{thm}
Let $1 \leq \rho < 4/3$.
If the minmax regret assignment problem admits a polynomial-time
$\rho$-approximation algorithm on complete bipartite graphs with 
cost intervals $[0,1]$ or $[1,1]$, then the minimum vertex cover
problem admits a polynomial-time $(3\rho-2)$-approximation algorithm.
\end{thm}
\begin{proof}
Let $G=(V,E)$ be an instance of vertex cover. Consider the following LP relaxation of this problem:
$$\begin{array}{lll}
	\min &\displaystyle \sum_{v\in V} x_v \\
	& x_u + x_v\geq 1 & \{u,v\}\in E\\
	& 0\leq x_v\leq 1 &  v\in V
\end{array}
$$
We will use the following result (Nemhauser–Trotter~\cite{NT75}). In any optimal extreme solution to the relaxation we have $x_v\in \{0,0.5,1\}$, $v\in V$. Furthermore, there is an optimal vertex cover in $G$ that contains all nodes with $x_v=1$ and does not contain any node with $x_v=0$.  Let $V_1,V_{\frac{1}{2}}, V_0$ be the partition of the node set $V$ that corresponds to the values of the variables $x_v$, $v\in V$.
Let $G_{0.5}=(V_{0.5},E_{0.5})$ be the subgraph of $G$ induced by nodes $V_{0.5}$ and set $n=|V_{0.5}|$. We get
$$\tau(G)=|V_1|+\tau(G_{0.5}).$$
The restriction of $\pmb{x}$ to $G_{0.5}$ is optimal to the relaxation, which gives the lower bound
$$\tau(G_{0.5})\geq n/2$$
We build graph $H[G_{0.5}]$ and invoke a $\rho$-approximation algorithm for \textsc{RAss} in $\overline{H}[G_{0.5}]$. Suppose that the algorithm returns solution $M$ such that $R(M)\leq \rho R^*$. Because $H[G_{0.5}]-M$ is bipartite, we can find in polynomial time a minimum vertex cover $D$ in $H[G_{0.5}]-M$ (K{\"o}nig's theorem) and
$$|D|=\nu(H[G_{0.5}]-M)=R(M)$$
We now retrieve a vertex cover $C$ in $G_{0.5}$ from $D$ in polynomial time (see Lemma~\ref{lem1}). We get
$$|C|\leq R(M)-n$$
Subtracting $\tau(G_{0.5})$ from both sides, we obtain
$$|C|-\tau(G_{0.5})\leq R(M)-n-\tau(G_{0.5})=R(M)-R^*\leq (\rho-1)R^*$$
Because $R^*=\tau(G_{0.5})+n$ and $\tau(G_{0.5})\geq n/2$, we obtain $R^*\leq 3\tau(G_{0.5})$. In consequence
$$|C|-\tau(G_{0.5})\leq (\rho-1)3\tau(G_{0.5}) $$
and
$$|C|\leq (3\rho-2)\tau(G_{0.5})$$
Consider the vertex cover $C'=V_1\cup C$ in $G$. We obtain
$$|V_1|+|C|\leq |V_1|+(3\rho-2)\tau(G_{0.5})\leq (3\rho-2)(|V_1|+\tau(G_{0.5}))=(3\rho-2)\tau(G)$$
\end{proof}

\begin{cor}
Assume that UGC is true. Then it is NP-hard to approximate
the minmax regret assignment problem within any constant factor strictly
smaller than $4/3$, even on complete bipartite graphs in which every
edge has cost interval either $[0,1]$ or $[1,1]$.
\end{cor}
\begin{proof}
If $\rho<\frac{4}{3}$, then $3\rho-2<2$, so we could use the approximation algorithm for \textsc{RAss} to approximate \textsc{VCover} with a worst case ratio less than~2. This contradicts Theorem~\ref{thm6}.
\end{proof}

\section{Minmax regret spanning tree}

Let $G=(V,E)$ be a connected undirected graph and let $\mathcal{T}$ be the set of all spanning trees in $G$. Using the notations from Section~\ref{sec:comb}, we consider the following minmax regret spanning tree problem:
$$R^*=\min_{T\in \mathcal{T}}R(T)=\min_{T\in \mathcal{T}}\max_{\pmb{c}\in \mathcal{U}} (f(T,\pmb{c})-f^*(\pmb{c})).$$
The minmax regret spanning tree in strongly NP-hard even if all edges have cost interval [0,1]~(see~\cite{BKP95, AH04, AL04}). The version of the problem in which all cost intervals are $[0,1]$ is equivalent to central spanning tree, where we seek a spanning tree in $G$ of the minimum eccentricity, i.e $\min_{T\in \mathcal{T}}\max_{T'\in \mathcal{T}} |T'\setminus T|$. Recently, Lee, Tsai, and Wang~\cite{LTW25} proved that the central spanning tree problem is hard to approximate within a factor of $1153/1152\approx 1.000868$. 
They use a reduction from the maximum independent set problem.
In this paper, we improve this inapproximability bound by using a reduction from the bounded 3-dimensional matching problem.

Let us denote by $c(G-T)$ the number of connected components in the graph obtained by removing all edges in $T$ from $G$. 
\begin{prop}
\label{prop1}
Assume that  all cost intervals are $[0,1]$. Then, the following equality is true:
\begin{equation}
\label{e0}
R^*=|V|-\max_{T\in \mathcal{T}} c(G-T)
\end{equation}
\end{prop}
\begin{proof}
Fix a spanning tree $T$ and consider the inner adversarial problem $\max_{\pmb{c}\in \mathcal{U}} (f(T,\pmb{c})-f^*(\pmb{c}))$. It is well known that in the worst scenario we set $c_e=1$ for $e\in T$ and $c_e=0$ for $e\notin T$. Because $|T|=|V|-1$ for each $T\in \mathcal{T}$, we get
\begin{equation}
\label{e2}
R(T)=\max_{T'\in\mathcal T}|T'\setminus T| =|V|-1-\min_{T'\in\mathcal T}|T\cap T'|.
\end{equation}
Now consider the graph $G-T$, and let
$k=c(G-T)$. Any spanning tree $T'$ must
contain at least $k-1$ edges of $T$ to
connect the $k$ components of $G-T$.
Consequently, $|T\cap T'|\ge k-1$.
Conversely, a spanning forest of $G-T$,
consisting of spanning trees of its $k$
components, can be extended to a spanning
tree of $G$ by adding exactly $k-1$
edges of $T$. Hence,
\[
\min_{T'\in\mathcal T}|T\cap T'|
=k-1=c(G-T)-1.
\]
Using~(\ref{e2}), we obtain
$$R(T)=|V|-c(G-T)$$
and thus
$$R^*=|V|-\max_{T\in \mathcal{T}} c(G-T)$$
\end{proof}

Let us define the following bounded 3-dimensional matching (\textsc{3dm} for short) problem. We are given three disjoint sets of elements $X=\{x_1,\dots,x_n\}$, $Y=\{y_1,\dots,y_n\}$, $Z=\{z_1,\dots,z_n\}$ such that $|X|=|Y|=|Z|=n$ and a set of $m$ triples $\mathcal{F}\subseteq X\times Y\times Z$. In addition each element of $W=X\cup Y \cup Z$ appears in at most $d$ triples, so $m\leq d\cdot n$. A set $M\subseteq \mathcal{F}$ is called \emph{matching} if no element of $W$ is contained in more than one triple in $M$. The goal is to
find a maximum cardinality matching $M^*$.

\begin{thm}[\cite{BFGP23}, Theorem~4]
\label{thm1}
There exists a constant $0<\gamma <1$, such that it is NP-hard to distinguish the instances of \textsc{3dm} problem in which $|M^*|=n$, from those in which $|M^*|\leq (1-\gamma )n$.
\end{thm}

\begin{thm}
\label{thm2}
There is a constant $0<\delta<1$, such that there is no $(1+\delta)$-approximation algorithm for minmax regret spanning tree with interval costs $[0,1]$, unless P=NP.
\end{thm}
\begin{proof}
Given instance $(X,Y,Z,\mathcal{F})$, $|X|=|Y|=|Z|=n$ of \textsc{3dm}, we construct the following instance of the minmax regret minimum spanning tree. Graph $G=(V,E)$ is constructed as follows. The set of nodes is $V=V_{W}\cup V_{\mathcal{F}}\cup\{w\}$. Set $V_W$ contains node $u_i$ for every element $i\in W=X\cup Y\cup Z$. Set $V_{\mathcal{F}}$ contains node $v_f$ for each triple $f\in \mathcal{F}$. Hence $V$ contains  $3n+m+1$ nodes. The set of edges is formed as follows. For each $u_i,u_j\in V_{W}$ such that $u_i\neq u_j$, we create an edge $\{u_i,u_j\}$. Hence the node set $V_W$ is a clique of size $3n$.
 For each triple $f=(x,y,z)\in \mathcal{F}$, we create three edges $\{v_f,x\}$, $\{v_f,y\}$, $\{v_f,z\}$. Finally, we add edges $\{w,v_f\}$ for each $f\in \mathcal{F}$. All edges have cost interval $[0,1]$. A sample reduction is shown in Figure~\ref{figred}.

\begin{figure}[htbp]
\begin{center}
\includegraphics[height=6cm]{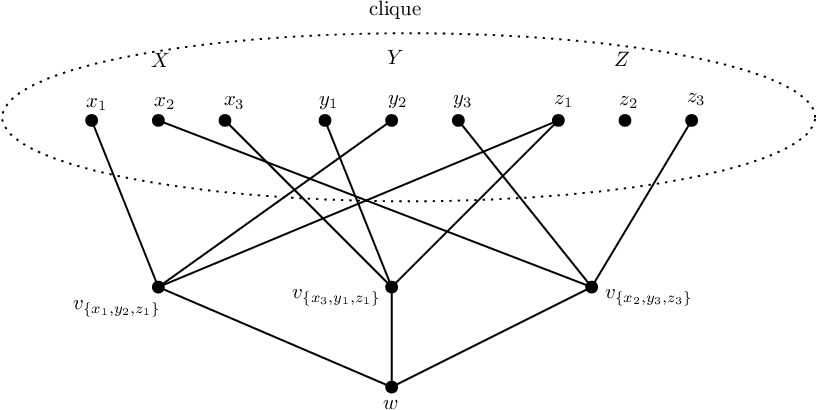}
\caption{A sample reduction.}
\label{figred}
\end{center}
\end{figure}

\begin{cla}
Let $M^*$ be a maximum cardinality matching in the instance $(X,Y,Z,\mathcal{F})$. 
The following equality is true
\begin{equation}
\label{e3}
\max_{T\in \mathcal{T}} c(G-T)=|M^*|+2
\end{equation}
\end{cla}
Let $M^*=\{F_{j_1},\dots,F_{j_p}\}$, $|M^*|=p$. We form a spanning tree $T'$ as follows. We add all edges $\{w,v_f\}$, $f\in \mathcal{F}$ to $T'$. For each triple in $f\in M^*$ we add all edges between $v_f$ and the nodes in $V_W$ corresponding to the elements in $f$. Finally, we choose any element $i'\in W$ that appears in some triple in $M^*$. We add edge $\{u_i',u_j\}$ for each element $j\in W$ that does not appear in any $f\in M^*$. It is easy to verify that the set of selected edges forms a spanning tree $T'\in \mathcal{T}$. Let us count the number of connected components $c(G-T')$.  After removing the edges in $T'$ form $G$ we get isolated node $w$, $p$ isolated nodes corresponding to triples in $M^*$ and one connected component containing all nodes in $V_W$ and all nodes $v_f\in V_{\mathcal{F}}$ for $f\notin M^*$. Hence $c(G-T')=p+2$ and
$$\max_{T\in \mathcal{T}} c(G-T)\geq c(G-T')= p+2\geq |M^*|+2$$
Let $T^*\in \mathcal{T}$ be a spanning tree in $G$ that maximizes $c(G-T)$. We consider two cases:
\begin{enumerate}
	\item All nodes in $V_W$ belong to the same connected component $C$ in graph $G-T^*$. Let $V'_{\mathcal{F}}\subseteq V_{\mathcal{F}}$ be the set of isolated nodes in $G-T^*$ that are in $V_{\mathcal{F}}$. We claim that the triples in $\mathcal{F}$ that correspond to the nodes in $V'_{\mathcal{F}}$ form a matching $M$. Indeed, if two such triples, say $f$ and $f'$ contain a common element $i$, then we can form a cycle $w-v_f-u_i-v_{f'}-w$ which contradicts the fact that $T$ is a spanning tree. Each connected component in $G-T^*$, other than $C$, is either an isolated node $v_f\in V'_{\mathcal{F}}$ or belongs to the one connected component containing $w$. Hence $c(G-T^*)\leq |V'_{\mathcal{F}}|+2\leq |M^*|+2$
	\item There are at least two connected components in $G-T^*$ that contain nodes in $V_W$.  Because the nodes in $V_W$ form a clique, this is  possible only in one situation: one connected component contains a single node $u_{i'}\in V_W$ and all the remaining nodes are in the second connected component denoted by $C$. Hence $T^*$ contains all edges of the form $\{u_{i'},u_j\}$ for $j\in W\setminus\{i'\}$. Each node $v_f\in V_{\mathcal{F}}$ that corresponds to triple $f\in \mathcal{F}$ has at least two incident nodes in $C$. Hence at least one of them is not in $T^*$, because $T^*$ does not contain a cycle. In what follows every node $v_f\in V_{\mathcal{F}}$ belongs to $C$. We thus conclude that $c(G-T^*)\leq 3$. Because $|\mathcal{F}|\geq 1$ and thus $|M^*|\geq 1$, we get $c(G-T^*)\leq |M^*|+2$
	\end{enumerate}
The 	above two cases lead to
$$\max_{T\in \mathcal{T}} c(G-T)=c(G-T^*)\leq |M^*|+2$$
which completes the proof of the claim. Equation~(\ref{e3}) together with Proposition~\ref{prop1} leads to the following equality
\begin{equation}
\label{eq4}
R^*=|V|-|M^*|-2=3n+m-1-|M^*|
\end{equation}
Equation~(\ref{eq4}) leads to the following two implications:
$$
\begin{aligned}
|M^*|=n
&\implies R^*=2n+m-1,\\[4pt]
|M^*|\le (1-\gamma)n
&\implies R^*\ge 2n+m-1+\gamma n.
\end{aligned}
$$
Hence and because $m\leq dn$,  the gap is
$$\frac{2n+m-1+\gamma n}{2n+m-1}=1+\frac{\gamma n}{2n+m-1}\geq 1+\frac{\gamma n}{2n+dn-1}>1+\frac{\gamma n}{2n+dn}=1+\frac{\gamma}{2+d}$$
where $\gamma$ and $d$ are constant. Hence if we could approximate \textsc{RSt} within $1+\frac{\gamma}{2+d}$, then we could also solve the NP-hard problem in polynomial time (see Theorem~\ref{thm1}).
\end{proof}
Theorem~\ref{thm1} is true if $d=3$, so the approximation ratio is $1+\frac{\gamma}{5}$.

\begin{thm}[\cite{CH06, CH09}, Theorem~A]
There are instances $(X,Y,Z,\mathcal{F})$ of \textsc{3dm} with $|X | = |Y | = |Z |=n$ and  each element occurs in exactly $d=2$ triples such that it is NP-hard to distinguish between instances with $|M^*| > 0.979338843n$
and $|M^*| < 0.9690082645n$.
\end{thm}

\begin{thm}
There is no $\delta$-approximation algorithm for the minmax regret spanning tree problem with $1\leq \delta \leq 1.00256937$ even if all edges have cost interval $[0,1]$.
\end{thm}
\begin{proof}
Using the reduction from Theorem~\ref{thm2} and the fact the $m=2n$, we get
$$R^*=3n+m-1-|M^*|=5n-1-|M^*|$$
We get the following implications:
$$
\begin{aligned}
|M^*| > 0.979338843n
&\implies R^*<4.020661157n-1,\\[4pt]
|M^*| < 0.9690082645n
&\implies R^*>4.0309917355n-1.
\end{aligned}
$$
and the gap is
$$\frac{4.0309917355n-1}{4.020661157n-1}> \frac{4.0309917355}{4.020661157}>1.00256937$$
\end{proof}
Notice that this bound is greater than the one obtained in~\cite{LTW25}.


\end{document}